\documentclass[twocolumn,superscriptaddress]{revtex4-2}
\usepackage[utf8]{inputenc}
\usepackage{subfigure}
\usepackage{graphicx}
\usepackage{array}
\usepackage{xcolor}
\usepackage{amsmath}
\usepackage{amsxtra}
\usepackage{amstext}
\usepackage{amssymb}
\usepackage{amsfonts}
\usepackage{latexsym}
\usepackage{verbatim}
\usepackage{braket}
\usepackage[colorlinks=true, allcolors=blue]{hyperref}

\begin{document}

\title{Quantum Correlations beyond Entanglement generated in a Raman-Driven Quantum Beat Laser}

\author{Faiza Saleem}
\affiliation{Department of Physics, Quaid-i-Azam University, Islamabad 45320, Pakistan}

\author{Shakir Ullah}
\email{shakir@qau.edu.pk}
\affiliation{Department of Physics, Quaid-i-Azam University, Islamabad 45320, Pakistan}

\author{Fazal Ghafoor}
\affiliation{Department of Physics, COMSATS University Islamabad, Islamabad 45550, Pakistan}

\date{\today}

\begin{abstract}
Entanglement and quantum discord characterize distinct forms of quantum correlations that serve as resources in various quantum information processing protocols. In this work, we investigate their dynamics in a Raman-driven quantum beat laser with initially uncorrelated single-mode Gaussian states of the cavity field. Using the covariance matrix formalism, we find that the correlations exhibit damped oscillations. Within the driving range considered, increasing the Rabi frequency of driving Raman-fields enhances both correlations and advances the first entanglement extinction, while their relative phase facilitates controlled switching between entangled and separable states. Gaussian discord remains nonzero during finite intervals in which the cavity modes are separable, providing an explicit
example of quantum correlations beyond entanglement. Greater nonclassicality of the input modes strengthens entanglement, whereas input purity has little influence at fixed nonclassicality within the regimes studied. It is further observed that cavity losses suppress the revivals of entanglement. The numerical study uses experimentally
motivated cavity scales together with stated gain-medium and input-state
assumptions. These results identify coherent driving as a means of controlling continuous-variable quantum correlations beyond entanglement.
\end{abstract}
 
\maketitle

\section{Introduction}
Quantum correlations~\cite{JKadlec24,MAmazioug18} offer resources for quantum information processing tasks and differentiate quantum systems from their classical counterparts. Entanglement serves as a resource for various protocols, for instance, quantum teleportation~\cite{CHBennett93,HSQureshi20_TviaBS,NChabar26_ENvsT,HSQureshi22_TviaPC}, networking~\cite{APatil22}, and dense coding~\cite{KMattle96}, where correlations between subsystems enable tasks which cannot be accomplished through classical communication alone. However, entanglement does not fully characterize the quantum correlations present in mixed states. Quantum discord, introduced independently in Refs.~\cite{HOllivier01,LHenderson01}, captures the discrepancy between quantum extensions of classically equivalent expressions for mutual information. Even separable states can exhibit discord, showing quantum correlations beyond entanglement. Its relevance to mixed-state quantum computation and other information-processing tasks has motivated considerable interest in the generation and control of discordant quantum states~\cite{ADattaShaji08,KModi12}.

Continuous-variable (CV) optical systems provide a natural setting for investigating such quantum correlations through the field quadratures~\cite{SLBraunstein05,CWeedbrook12}. Gaussian states are particularly useful as their properties can be completely characterized by their first moments and covariance matrices, allowing the dynamics of multi-mode fields to be analyzed through a finite set of quantities~\cite{GAdesso14}. Within this framework, logarithmic negativity provides a quantitative measure of entanglement~\cite{GVidal02,GAdesso07}, while Gaussian quantum discord is obtained by minimizing the conditional entropy over local Gaussian measurements~\cite{PGiorda10,GAdesso10}. Evaluating both measures for the same evolving quantum state distinguishes the loss of entanglement from the disappearance of more general quantum correlations. This distinction is particularly relevant in driven cavity systems, where coherent interactions and dissipation jointly determine the time interval over which correlations remain available.

Coherently driven atom--field systems offer mechanisms for generating and controlling correlated optical modes. In correlated spontaneous-emission lasers (CELs), atomic coherence can establish correlations between the evolved cavity modes~\cite{HSQureshi21_ENinCEL,HTTan05,HXiong05}. Quantum beat lasers (QBLs) provide a related setting in which the coupling of atomic transitions to two quantized modes enables the generation of quantum correlations~\cite{SUllah19_STinQBL,HSQureshi23_DinQBL,MHShah26_STinRDQBL}. Other works studied two-mode Gaussian entanglement and its dependence on input nonclassicality, thermal noise, and the strength of the classical driving field~\cite{APFang10,MAmazioug24}. These studies established the importance of both the initial field states and the atomic driving mechanism in determining the resulting inter-modal quantum correlations.

The Raman-driven quantum beat laser (RDQBL) extends this approach via a four-level atomic system driven by two classical fields in Raman configuration. The external fields couple two intermediate levels to a common upper level, while the two input cavity modes couple the intermediate levels to the ground level. This arrangement induces atomic coherence through a Raman-type process and avoids the need to drive a dipole-forbidden transition directly~\cite{SQamar08}. Hence, the amplitudes and relative phase of the external fields provide adjustable parameters for controlling the cavity-field dynamics, and consequently the correlations. In our earlier work, we studied entanglement in this Raman-driven configuration using Simon's separability criterion, considering general single-mode Gaussian inputs~\cite{SUllah19_ENinRDQBL}. That study established the influence of input nonclassicality, purity, driving intensity, relative phase, and cavity damping on the inseparability of the evolved field.

Our previous studies also investigated the relationships between various quantum correlations in a linear beam splitter~\cite{HSQureshi18}, a CEL~\cite{SUllah19_QCinCEL}, and a parametric converter~\cite{HSQureshi20_QCinPC,HSQureshi26_EinPC}. These works demonstrated the importance of analyzing different correlation measures within a single setup of interest. More recently, we investigated coherence-controlled Gaussian quantum discord in a three-level QBL driven by a single classical field~\cite{HSQureshi23_DinQBL}. Although these studies established entanglement control in the RDQBL system and discord generation in a directly driven QBL, they address different configurations or different aspects of the correlations. However, a question can be raised, for instance, can the two cavity modes retain quantum correlations after their entanglement vanishes? An entanglement criterion alone cannot resolve this question, we therefore evaluate Gaussian quantum discord alongside entanglement in the present work in a four-level Raman-driven configuration. To this end, the effects of driving amplitude, phase, and input-state preparation must be distinguished to identify which parameters enhance correlations and which change the entanglement status of the field. A joint analysis therefore provides information that is unavailable from the inseparability dynamics alone. Note that, our numerical study uses experimentally motivated cavity scales together with stated gain-medium and input-state assumptions~\cite{JLee14,MMucke10}.

In this paper, we study the temporal evolution of logarithmic negativity and Gaussian quantum discord for initially separable single-mode Gaussian states (SMGSs) in an RDQBL system. The main contribution is a quantitative extension of the earlier Raman-driven entanglement analysis to correlations beyond entanglement, together with a direct comparison of their persistence under identical dynamical conditions. We examine the influences of various system parameters on quantum correlations. In addition, we identify temporal regimes in which Gaussian discord survives after entanglement vanishes. These regimes show the distinction between entanglement and discord in the present configuration. Therefore, our analysis clarifies how coherent driving can adjust the evolution of quantum correlations beyond the entanglement boundary.

This paper is organized as follows. Sec.~\ref{sec:model} presents the RDQBL model and derives the reduced cavity-field dynamics and the equations controlling the relevant field moments. Sec.~\ref{sec:cavity_modes} describes the Gaussian input states and constructs the covariance matrix of the evolved two-mode field. Sec.~\ref{sec:QC} evaluates entanglement and Gaussian quantum discord, analyses the influence of the system parameters, and compares their temporal behavior. Finally, Sec.~\ref{sec:conclusion} summarizes the main findings and their implications.
 
\section{Model}\label{sec:model}
\begin{figure}[t]
	\centering
	\includegraphics[width=3.0in]{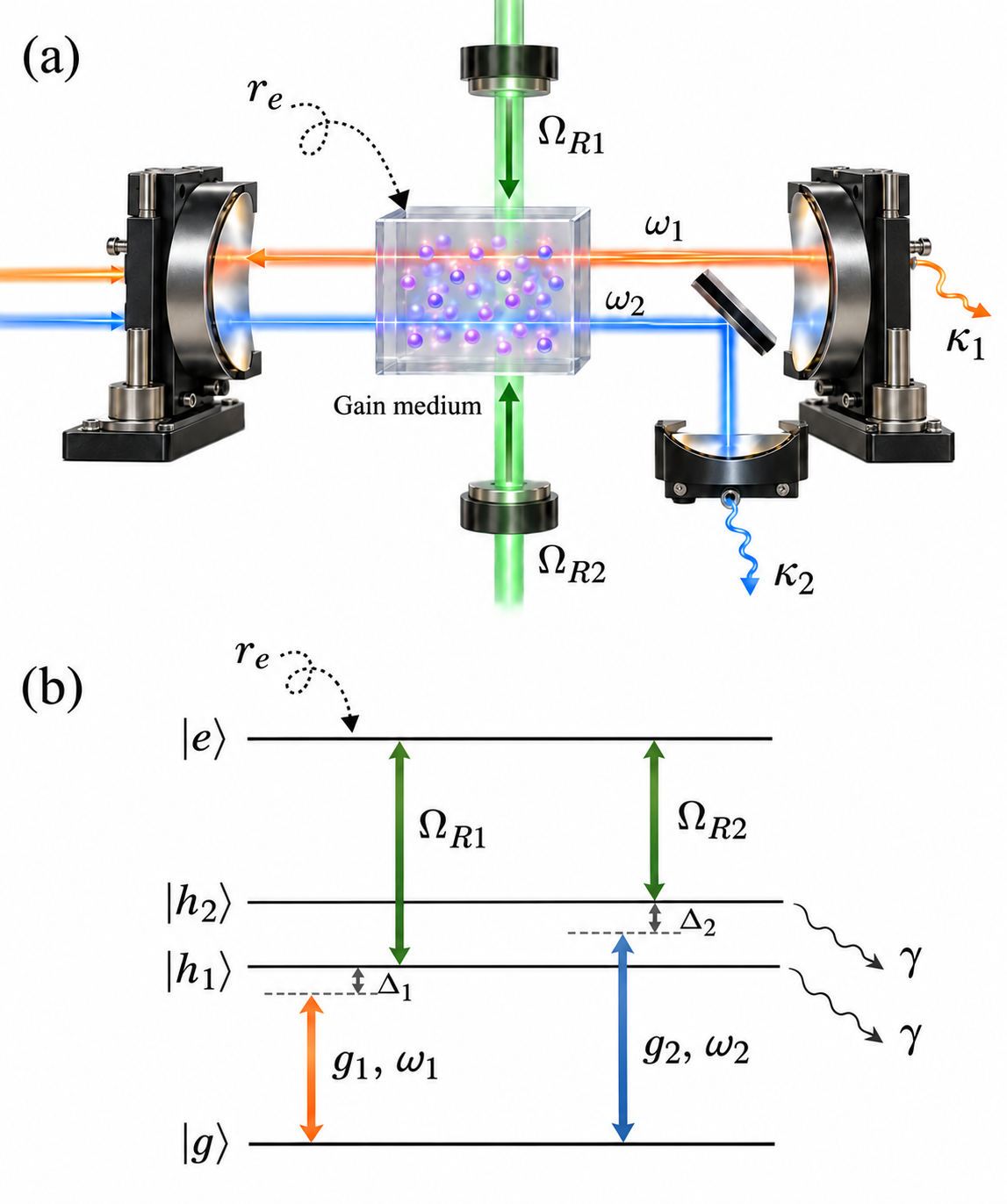}\newline
	\caption{(a) Schematic of the system showing a four level atomic system placed inside a doubly resonant optical cavity of the RDQBL. (b) An idealized atom of the cavity medium, here cavity photons are taken simultaneously by certain atom of the medium, while the Raman-driving fields, through their amplitudes and relative phase, bring the absorption process in coherence with the one of spontaneous emission to control entanglement and discord.}
	\label{Comb Modl}
\end{figure}

A four-level atomic system is considered as the gain medium, which is placed inside a doubly resonant optical cavity of the RDQBL system, as shown in the Fig.~\ref{Comb Modl}. The atomic model constitutes a hierarchy of energy states, a ground state $ \ket {g} $, two closely spaced non-degenerate states $ \ket {h_{1}}, \ket {h_{2}}  $, and an excited state $ \ket {e} $.
Two classical laser fields (called Raman-fields) characterized by different frequencies, the Rabi-frequencies $  \Omega_{R1}$ and $\Omega_{R2} $ with carrier frequencies $ f_{1}$ and $f_{2} $ stimulate effective coupling occurring solely between the intermediate and excited states. Likewise, two cavity fields accompanied by two separate frequencies $ \omega_{1}$ and $\omega_{2} $, drive the allowed transitions from ground to intermediate states with coupling strength $ g_{1}$ and $g_{2} $, respectively.

Initially, atomic population is pumped into the excited state $ \ket {e} $ at a stabilized rate $ 	r_{e} $, setting the stage within the system for dynamic interactions. In the relevant  electric dipole and rotating wave approximations, we write the system Hamiltonian in the form of
\begin{equation}
	H_{\text{tot}} = H_{\text{o}} + H_{\text{int}},
	\label{Htot}
\end{equation}%
where $H_{\text{o}}$ and $ H_{\text{int}}$ are, respectively, the  free part and  interaction part of the Hamiltonian, which are given by
\begin{eqnarray}
	H_{\text{o}} &= & \hbar [ \nu_{g} \ket {g} \bra{g}+ \nu_{h_{1}} \ket {h_{1}} \bra{h_{1}}+ \nu_{h_{2}} \ket {h_{2}} \bra{h_{2}}\nonumber \\ &&+ \nu_{e} \ket {e} \bra{e}],
	\label{HNot}
\end{eqnarray}
and
\begin{align}
	H_{\text{int}} = &  \hbar[g_{1}\hat{a}_{1} e^{\text{i}\Delta_{1}t}\ket {h_{1}} \bra{g} + g_{2} \hat{a}_{2}e^{\text{i} \Delta_{2}t}\ket{h_{2}} \bra{g} -\frac{1}{2}\nonumber \\  & (\Omega_{R_{1}}e^{\text{i}\phi_{1}} \ket{e} \bra{h_{1}}+ \Omega_{R_{2}} e^{\text{i}\phi_{2}}\ket{e} \bra{h_{2}})+\text{H.c}].
	\label{HInter}
\end{align}
In the above, $\hat{a}_{1}^{\dagger} (\hat{a}_{1})$ and $\hat{a}_{2}^{\dagger} (\hat{a}_{2})$ represent the creation (annihilation) operators associated with first and second cavity modes, respectively, while $ \phi_{1}$ and $ \phi_{2} $ are the phases of the corresponding classical fields. The term $ \Delta_{1} =  \nu_{h_{1} g}-\omega_{1}$, $ \Delta_{2} = \nu_{h_{2} g}-\omega_{2} $ in Eq.~\eqref{HInter}, specifies detuning parameters for the cavity modes which offsets the frequencies from their relative atomic transitions.

\subsection{Dynamical Equations}
The quantum state evolution of the proposed system is described through the Lindblad density operator $\rho$, whose dynamics under interaction Hamiltonian $H_{\text{int}}$ is governed by the following equation
\begin{equation}
	\dot{\rho}=-\frac{\text{i}}{\hbar}[	H_{\text{int}},\rho]+ \sum_{j=1}^{2}\kappa_j
	\left(2\hat a_j\rho\hat a_j^\dagger
	-\hat a_j^\dagger\hat a_j\rho
	-\rho\hat a_j^\dagger\hat a_j\right),
	\label{rho_dot Oprt AFI}
\end{equation}
where $\kappa_j$ is cavity field damping rate. For now, we proceed our calculations without loss terms, and later we include them in the full form of the master equation. By employing standard laser theory approach~\cite{MOScully97}, we perform an explicit calculation for the RDQBL system’s dynamics and obtain the reduced density matrix for the cavity field by taking the trace over atomic variables
\begin{align}
	\dot{\rho}_{f}&=-\frac{\text{i}}{\hbar} \text{tr}_{\text{atom}}[H_{\text{int}},\rho] \nonumber \\ 
	&  = -\text{i}g_{1} e^{-\text{i}\Delta_1 t}[\hat{a}_{1}^{\dagger} ,\rho_{h_{1}g}]-\text{i}g_{2}e^{-\text{i}\Delta_2 t}[\hat{a}_{2}^{\dagger} ,\rho_{h_{2}g}]+\text{H.C} ,
	\label{rho_dot Oprt}
\end{align}
We obtain the relevant density matrix elements using Eq.~\eqref{rho_dot Oprt}, keeping terms up to the first order in the coupling constants
\begin{align}
	\dot{\rho}_{h_{1}g}	= & -(\gamma +\text{i}\Delta)\rho_{h_{1}g}-\text{i} g_{1} (\hat{a}_{1}\rho_{gg}-\rho_{h_{1}h_{1}}\hat{a}_{1})+ \nonumber \\ &\text{i} g_{2} \rho_{h_{1}h_{2}}\hat{a}_{2} +\text{i} \frac{\Omega_{R_{1}}}{2}  e^{-\text{i}\phi_{1}} \rho_{eg},
	\label{dotrho_h1g}
\end{align}
\begin{align}
	\dot{\rho}_{h_{2}g}	= & -(\gamma +\text{i}\Delta)\rho_{h_{2}g}-\text{i} g_{2} (\hat{a}_{2}\rho_{gg}-\rho_{h_{2}h_{2}}\hat{a}_{2})+ \nonumber \\ & \text{i} g_{1} \rho_{h_{2}h_{1}}\hat{a}_{1} +\text{i} \frac{\Omega_{R_{2}}}{2}  e^{-\text{i}\phi_{2}} \rho_{eg},
	\label{dotrho_h2g}
\end{align}
\begin{align}
	\dot{\rho}_{eg}	= & -(\gamma +\text{i}\Delta)\rho_{eg}+\text{i} g_{1} \rho_{eh_{1}}\hat{a}_{1} + \text{i} g_{2} \rho_{eh_{2}}\hat{a}_{2} +\nonumber \\ &\text{i} \frac{\Omega_{R_{1}}}{2}  e^{\text{i}\phi_{1}} \rho_{h_{1}g}+\text{i} \frac{\Omega_{R_{2}}}{2}  e^{\text{i}\phi_{2}} \rho_{h_{2}g},
	\label{dotrho_eg}
\end{align}
where $\gamma$ is the decay rate of the atomic states to other lower states~\cite{MKiffner07}, which is being induced phenomenologically. For the sake of simplicity, we consider equal detunings, that is, $ \Delta_{1} = \Delta_{2} = \Delta $.

Likewise, equations for the matrix elements, where coupling constants are considered up to the zeroth order, are obtained as 
\begin{equation}
	\dot{\rho}_{gg}= 0,
	\label{Zero Or eq}
\end{equation}
\begin{equation}
	\dot{\rho}_{h_{1}h_{1}}	=  -\gamma \rho_{h_{1}h_{1}} +\text{i} \frac{\Omega_{R_{1}}}{2}  e^{-\text{i}\phi_{1}} \rho_{eh_{1}}-\text{i} \frac{\Omega_{R_{1}}}{2}  e^{\text{i}\phi_{1}} \rho_{h_{1}e} ,
	\label{dotrho_h11}
\end{equation}
\begin{equation}
	\dot{\rho}_{h_{2}h_{2}}	=  -\gamma \rho_{h_{2}h_{2}} +\text{i} \frac{\Omega_{R_{2}}}{2}  e^{-\text{i}\phi_{2}} \rho_{eh_{2}}-\text{i} \frac{\Omega_{R_{2}}}{2}  e^{\text{i}\phi_{2}} \rho_{h_{2}e} ,
	\label{dotrho_h22}
\end{equation}
\begin{equation}
	\dot{\rho}_{h_{1}h_{2}}	=  -\gamma \rho_{h_{1}h_{2}} +\text{i} \frac{\Omega_{R_{1}}}{2}  e^{-\text{i}\phi_{1}} \rho_{eh_{2}}-\text{i} \frac{\Omega_{R_{2}}}{2}  e^{\text{i}\phi_{2}} \rho_{h_{1}e} ,
	\label{dotrho_h12}
\end{equation}
\begin{equation}
	\dot{\rho}_{h_{1}e}	=  -\gamma \rho_{h_{1}e} +\text{i} \frac{\Omega_{R_{1}}}{2}  e^{-\text{i}\phi_{1}} (\rho_{ee}-\rho_{h_{1}h_{1}})-\text{i} \frac{\Omega_{R_{2}}}{2}  e^{-\text{i}\phi_{2}} \rho_{h_{1}h_{2}} ,
	\label{dotrho_h1e}
\end{equation}
\begin{equation}
	\dot{\rho}_{h_{2}e}=  -\gamma \rho_{h_{2}e} +\text{i} \frac{\Omega_{R_{2}}}{2}  e^{-\text{i}\phi_{2}} (\rho_{ee}-\rho_{h_{2}h_{2}})-\text{i} \frac{\Omega_{R_{1}}}{2}  e^{-\text{i}\phi_{1}} \rho_{h_{2}h_{1}} ,
	\label{dotrho_h2e}
\end{equation}
and	
\begin{align}
	\dot{\rho}_{ee}	= & -\gamma \rho_{ee} +\bigg(\text{i} \frac{\Omega_{R_{1}}}{2}  e^{\text{i}\phi_{1}} \rho_{h_{1}e}+\text{i} \frac{\Omega_{R_{2}}}{2}  e^{\text{i}\phi_{2}} \rho_{h_{2}e}+H.C\bigg)\nonumber \\ &+r_{e} \rho_{f}.
	\label{dotrho_ee}
\end{align}
In Eq.~(\ref{dotrho_ee}), the atoms are pumped at the rate $r_{e}$ to the excited state $\ket{e}$ in the gain medium. To obtain the steady state behavior for $ \rho_{h_{1} g } $ and $ \rho_{h_{2} g } $, we know all the time derivatives from Eqs.~(\ref{dotrho_h1g})-(\ref{dotrho_ee}) vanish, therefore equating the left hand side to be zero. Taking into account the vacuum dissipation of the cavity field and inserting the steady state results into Eq.~(\ref{rho_dot Oprt}), we arrive at the equation of motion for the reduced density operator $ \rho_{f} $, describing the evolved cavity field~\cite{MOScully97}, as
\begin{align}
	\dot{\rho}_{f}  = &
	\frac{1}{2}( [(\eta_{11}+\eta_{11}^{*})\hat{a}_{1}^{\dagger} \rho_{f}\hat{a}_{1}-\eta_{11}^{*} \hat{a}_{1}\hat{a}_{1}^{\dagger}\rho_{f}-\eta_{11}\rho_{f}\hat{a}_{1}\hat{a}_{1}^{\dagger}]\nonumber \\
	& +[(\eta_{22}+\eta_{22}^{*})\hat{a}_{2}^{\dagger} \rho_{f}\hat{a}_{2}- \eta_{22}^{*} \hat{a}_{2}\hat{a}_{2}^{\dagger}\rho_{f}-\eta_{22}\rho_{f}\hat{a}_{2}\hat{a}_{2}^{\dagger} ] \nonumber \\
	& +[(\eta_{12}+\eta_{21}^{*})\hat{a}_{1}^{\dagger} \rho_{f}\hat{a}_{2}-\eta_{21}^{*} \hat{a}_{1}^{\dagger}\hat{a}_{2}\rho_{f}-\eta_{12}\rho_{f}\hat{a}_{1}^{\dagger}\hat{a}_{2}] e^{\text{i}\Theta} \nonumber \\
	& +[(\eta_{21}+\eta_{12}^{*})\hat{a}_{2}^{\dagger} \rho_{f}\hat{a}_{1}-\eta_{12}^{*} \hat{a}_{1}\hat{a}_{2}^{\dagger}\rho_{f} -\eta_{21}\rho_{f}\hat{a}_{1}\hat{a}_{2}^{\dagger}] e^{-\text{i}\Theta})
	\nonumber \\
	&
	+\kappa_{1}(2 \hat{a}_{1} \rho_{f}\hat{a}_{1}^{\dagger}-\hat{a}_{1}^{\dagger}\hat{a}_{1} \rho_{f}-\rho_{f}\hat{a}_{1}^{\dagger}\hat{a}_{1} ) \nonumber \\
	&
	+\kappa_{2}(2 \hat{a}_{2} \rho_{f}\hat{a}_{2}^{\dagger}-\hat{a}_{2}^{\dagger}\hat{a}_{2} \rho_{f}-\rho_{f}\hat{a}_{2}^{\dagger}\hat{a}_{2} ),
	\label{dotrho_f cavity loss}
\end{align}
where,  
$	\Theta  =	\phi + ( f_{1} - f_{2} - \nu_{(h_{1}h_{2})} ) t   $, with relative phase $ \phi = \phi_{2} - \phi_{1} $ of the classical coupling fields. Note that \(f_1-f_2-\nu_{h_1h_2}=0\), as exact two-photon resonance is imposed here, so that the relative driving phase
\(\Theta=\phi\) remains constant. The relative phase of the two fields can be controlled in laboratory using multiple techniques. It may be adjusted by means of detuning~\cite{EAKorsunsky99}, which introduces linear time dependent phase shift and also be achieved via changes to the optical path length. The relative phase can also be controlled through dispersive media and electro-optic techniques to dynamically tune refractive index modulation~\cite{CChen90}. Moreover, the terms $ \eta_{11} $ and $ \eta_{22} $ specify how amplification and attenuation phenomena manifest in the laser cavity, while the interaction involving $ \ket{e} $ to $ \ket{h_{1}} $ and $ \ket{h_{2}} $ energy states of the Raman-driven coupling fields contribute to coherence captured by the off-diagonal matrix elements $ \eta_{12} $ and $ \eta_{21} $. Assuming an identical decay rate $\gamma$ across all atomic states and considering $g_{1}$ = $g_{2}$ = $g $, we have 
\begin{equation}
	\eta_{11}= \frac{2g^2 r_e  \Omega_{R_{1}}^{2}  (3\gamma +2\text{i}\Delta)}{\gamma(\gamma^2 +S)[S+4(\gamma+\text{i}\Delta)^2]},
	\label{eta_11}
\end{equation}
\begin{equation}
	\eta_{22}= \frac{2g^2 r_e  \Omega_{R_{2}}^{2}  (3\gamma +2\text{i}\Delta)}{\gamma(\gamma^2 +S)[S+4(\gamma+\text{i}\Delta)^2]},
	\label{eta_22}
\end{equation}
and
\begin{equation}
	\eta_{12}=\eta_{21}= \frac{2g^2 r_e  \Omega_{R_{1}}\Omega_{R_{2}}  (3\gamma +2\text{i}\Delta)}{\gamma(\gamma^2 +S)[S+4(\gamma+\text{i}\Delta)^2]},
	\label{eta_12}
\end{equation}
with $ S=\Omega_{R_{1}}^{2}+ \Omega_{R_{2}}^{2}$.

Next, the dynamical equations for the expectation values of the photon number and two photon correlation can be calculated using 
\begin{equation}
	\frac{d}{dt}\braket{A} =\text{tr}(A\dot{\rho}_{f}),
	\label{derivative Avg_A}
\end{equation}
where A is an arbitrary operator.
Thus, by considering $\kappa_{1}$ = $\kappa_{2}$ = $\kappa$, the corresponding moments are calculated as	
\begin{align}
	\frac{d}{dt}\braket{ \hat{a}_{1}\hat{a}^{\dagger}_{1}} = &\frac{1}{2}[(\eta_{11}+\eta_{11}^{*}-4\kappa)\braket{\hat{a}_{1}^{\dagger}\hat{a}_{1}}+\eta_{12}e^{\text{i}\phi}\braket{\hat{a}_{1}^{\dagger}\hat{a}_{2}}\nonumber \\ &+ \eta_{12}^{*}e^{-\text{i}\phi}\braket{\hat{a}_{1}\hat{a}_{2}^{\dagger}}+\eta_{11}+\eta_{11}^{*}],
	\label{derivative Avg_(a1dag a1)}
\end{align}
\begin{align}
	\frac{d}{dt}\braket{\hat{a}_{2}^{\dagger}\hat{a}_{2}}  &=\frac{1}{2}[(\eta_{22}+\eta_{22}^{*}-4\kappa)\braket{\hat{a}_{2}^{\dagger}\hat{a}_{2}}+\eta_{21}e^{-\text{i}\phi}\braket{\hat{a}_{1}\hat{a}_{2}^{\dagger}} \nonumber \\
	&+\eta_{21}^{*}e^{\text{i}\phi}\braket{\hat{a}_{1}^{\dagger}\hat{a}_{2}}+ \eta_{22}+\eta_{22}^{*}],
	\label{derivative Avg_(a2dag a2)}
\end{align}
\begin{align}
	\frac{d}{dt}\braket{\hat{a}_{1}\hat{a}_{2}^{\dagger}} = &\frac{1}{2}[(\eta_{11}+\eta_{22}^{*}-4\kappa)\braket{\hat{a}_{1}\hat{a}_{2}^{\dagger}}+(\eta_{12}\braket{\hat{a}_{2}^{\dagger}\hat{a}_{2}} \nonumber \\
	&+\eta_{21}^{*}\braket{\hat{a}_{1}^{\dagger}\hat{a}_{1}}+\eta_{12}+\eta_{21}^{*})e^{\text{i}\phi}],
	\label{derivative Avg_(a1 a2dag)}
\end{align}
\begin{align}
	\frac{d}{dt}\braket{\hat{a}_{1}^{\dagger}\hat{a}_{2}} = &\frac{1}{2}[(\eta_{11}^{*}+\eta_{22}-4\kappa)\braket{\hat{a}_{1}^{\dagger}\hat{a}_{2}}+(\eta_{21}\braket{\hat{a}_{1}^{\dagger}\hat{a}_{1}} \nonumber \\
	&+\eta_{12}^{*}\braket{\hat{a}_{2}^{\dagger}\hat{a}_{2}}+\eta_{21}+\eta_{12}^{*})e^{-\text{i}\phi}],
	\label{derivative Avg_(a1dag a2)}
\end{align}
\begin{align}
	\frac{d}{dt}\braket{\hat{a}_{1}\hat{a}_{2}}  =&\frac{1}{2}[(\eta_{11}+\eta_{22}-4\kappa)\braket{\hat{a}_{1}\hat{a}_{2}}+\eta_{12}e^{\text{i}\phi}\braket{\hat{a}_{2}\hat{a}_{2}} \nonumber \\
	&+\eta_{21}e^{-\text{i}\phi}\braket{\hat{a}_{1}\hat{a}_{1}}],
	\label{derivative Avg_(a1 a2)}
\end{align}
\begin{equation}
	\frac{d}{dt}\braket{\hat{a}_{1}\hat{a}_{1}} =(\eta_{11}-2\kappa)\braket{\hat{a}_{1}\hat{a}_{1}}+\eta_{12}e^{\text{i}\phi}\braket{\hat{a}_{1}\hat{a}_{2}},
	\label{derivative Avg_(a1 a1)}
\end{equation}
\begin{equation}
	\frac{d}{dt}\braket{\hat{a}_{2}\hat{a}_{2}} =(\eta_{22}-2\kappa)\braket{\hat{a}_{2}\hat{a}_{2}}+\eta_{21}e^{-\text{i}\phi}\braket{\hat{a}_{1}\hat{a}_{2}}.
	\label{derivative Avg_(a2 a2)}
\end{equation}
The above coupled rate equations can be solved both analytically and numerically.  Since the analytical solutions, without involving the strongly driven limit, are lengthy and complex, we focus on numerical results.
\section{Cavity Modes} \label{sec:cavity_modes}
\subsection{Inputs to the Cavity}
\label{In-Mod}
We consider two separable SMGSs as inputs to the cavity~\cite{MSKim02,LHRong06,WGe15}. The characteristic function corresponding to the two separable modes is given by
\begin{equation}
	\chi_{z_{1},z_{2}} =\text{exp}(-\frac{1}{2} z^{\dagger} C_{\text{in}} z),
	\label{chi_{z12}}
\end{equation}
where, $ z^{\dagger} = ( z_{1}^{\ast}, z_{1}, z_{2}^{\ast}, z_{2} ) $, denotes the row matrix with complex elements. The input covariance matrix of the two SMGSs, is given by
\begin{equation}
	C_{\text{in}} =
	\begin{pmatrix}
		C_{1}&  0 \\
		0 & C_{2}
	\end{pmatrix}.
	\label{C_in}
\end{equation}
In the above matrix, $	C_{1}=
\begin{pmatrix}
	p_{1} &q_{1} \\
	q_{1}^* & p_{1} 
\end{pmatrix},
\label{C_1} $
and
$	C_{2}=
\begin{pmatrix}
	p_{2} &q_{2} \\
	q_{2}^* &p_{2} 
\end{pmatrix},
\label{C_2} $ are the sub-covariance matrices of the first and second input modes, respectively. The matrix element $p_{k}$ is real and
$q_{k}=|q_{k}|e^{\text{i}\varphi_{k}}$ is complex, with $ k= 1,2 $. It is to be noted that the following initial conditions for the photon number and two photon correlations of the input cavity modes are used to solve the dynamical rate equations~\cite{MSKim02,LHRong06,WGe15}, for example, 
$ \braket{\hat{a}_{1}^{\dagger}\hat{a}_{1}}_{0} = p_{1} - \frac{1}{2}  $, $ \braket{\hat{a}_{1} \hat{a}_{1}}_{0} = - q_{1}  $, $ \braket{\hat{a}_{2}^{\dagger}\hat{a}_{2}}_{0} = p_{2} - \frac{1}{2}  $, $ \braket{\hat{a}_{2} \hat{a}_{2}}_{0} = - q_{2}  $, and $ \braket{\hat{a}_{1} \hat{a}_{2}^{\dagger}}_{0} =  \braket{\hat{a}_{1}^{\dagger}\hat{a}_{2}}^{\ast}_{0}  = \braket{\hat{a}_{1} \hat{a}_{2}}_{0} = 0 $.

Furthermore, we can express the covariance matrix elements in terms of purity $ \mu_{k} $ and non-classicality $ \tau_{k} $ of the input modes, as~\cite{LHRong06}
\begin{equation}
	p_{k}=\frac{1}{2}+\frac{\tau_{k}^{2}+\frac{1}{(2\mu_{k})^{2}}-\frac{1}{4}}{1-2\tau_{k}},
	\label{pq_k in1}
\end{equation}
and
\begin{equation}
	q_{k}=\frac{\tau_{k}-\tau_{k}^{2}+\frac{1}{(2\mu_{k})^{2}}-\frac{1}{4}}{1-2\tau_{k}}.
	\label{pq_k in2}
\end{equation}
Here, $\tau_{k}$ represents the non-classicality~\cite{CTLee91} associated with general SMGS which is defined as
$\tau_{k}= \text{max} (0, \frac{1}{2}-\lambda_{k}) ,
\label{tau_k in} $
where $ \lambda_{k} $ is the minimum eigenvalue of sub-covariance matrix $ C_{k}$. In the case of a non-classical Gaussian state, the degree of non-classicality $  \tau  $ falls within $ 0 \leq \tau \leq \frac{1}{2} $ , where $ \tau = \frac{1}{2} $  shows maximally non-classical state. Likewise, purity $ \mu_{k} $ of the general SMGS with sub-covariance matrix $C_k$ is defined as~\cite{MGAParis03},
$\mu_{k}=\frac{1}{2\sqrt{\det{C_{k}}}} ,
\label{mu_k in} $. Note that, values of purity $ \mu $ of Gaussian state lies in $ 0 \leq \mu \leq 1 $, where a state with $ \mu = 1 $ is pure and $ \mu < 1 $ is mixed.	

\subsection{Output from the Cavity}
\label{Out-Mod}
The coupled atom-field dynamics evolve the input modes into the corresponding output modes. The characteristic function of the output TMGS is expressed in terms of the complex amplitudes $ z_{1} $ and $ z_{2} $ as
\begin{equation}
	\chi_{z_{1},z_{2}}=\text{exp} (-\frac{1}{2} z^{\dagger} C_{\text{out}} z),
	\label{chi_z12 out}
\end{equation}
where $ z^{\dagger} = ( z_{1}^{\ast}, z_{1}, z_{2}^{\ast}, z_{2} ) $, and 
\begin{equation}
	C_{\text{out}} =
	\begin{pmatrix}
		\alpha &\sigma\\
		\sigma^{\dagger} &\beta 
	\end{pmatrix}.
	\label{C_out mod}
\end{equation}
is the output covariance matrix in the corresponding complex representation. Here, the block sub-matrices are represented as
\begin{equation}
	\alpha=
	\begin{pmatrix}
		m_{1} &m_{11} \\
		m_{11}^* &m_{1} 
	\end{pmatrix}, \text{\ \ \ \ }
	\beta=
	\begin{pmatrix}
		m_{2} &m_{22} \\
		m_{22}^* &m_{2} 
	\end{pmatrix},
	\label{beta submat}
\end{equation}
and 
\begin{equation}
	\sigma=
	\begin{pmatrix}
		m_{12} &m_{3} \\
		m_{3}^* &m_{12}^* 
	\end{pmatrix},
	\label{Sigma submat}
\end{equation}
where $\alpha$ and $\beta$ represent the first and second resulting cavity modes, while $\sigma$ shows the correlations between two resulting cavity modes of RDQBL system. The elements of sub-covariance matrices are the solutions of the dynamical equations, given in Eqs.~\eqref{derivative Avg_(a1dag a1)}--\eqref{derivative Avg_(a2 a2)}, which are evaluated using the initial conditions discussed in Sec.~\ref{In-Mod}. 

\section{Quantum Correlations}\label{sec:QC}
In this section, we present and analyze the generation and control of quantum correlations, for example, entanglement and discord, in a RDQBL system. In this connection, using the Hamiltonian given in Eq.~\eqref{Htot}, of the field-atom dynamics, the reduced density matrix of the cavity fields $ \dot{\rho}_{f}$ is obtained. The dynamical equations for the photon number and two-photon correlations, given in Eqs.~(\ref{derivative Avg_(a1dag a1)})-(\ref{derivative Avg_(a2 a2)}), are derived using Eq.~\eqref{derivative Avg_A}, which are the time-dependent elements of the output covariance matrix. We solve these equations using the initial conditions specifying the two input cavity modes. This matrix encodes the correlations generated during the evolution, and consequently the entanglement and discord, which is then followed by its analysis against the relevant controlled parameters.
\subsection{Quantum Entanglement}
\label{Qnt_Ent }
We quantify entanglement in the TMGS evolved by the proposed RDQBL system using logarithmic negativity. Generally, for a two-mode state $\rho^{AB}$, the negativity is defined as~\cite{GVidal02}
\begin{equation}
	\textit{N} (\rho^{AB}) = \frac{||(\rho^{AB})^{\text{tr}_B}||_1-1}{2}= - \sum_{\lambda_{k} < 0} \lambda_{k} ,
	\label{N_rho(AB) exp}
\end{equation}
where $ \lambda_{k} $ are the eigenvalues of $ \rho_{AB}^{\text{tr}_{B}} $, $\text{tr}_{B}$ represents partial transposition with respect to subsystem $B$, and $||O||_1 = \text{tr}\sqrt{O^{\dagger}O}$ is the trace norm, where $O$ is an ordinary operator. In such a situation, the logarithmic negativity is defined as
\begin{equation}
	\textit{E} (\rho^{AB}) =  \text{log}_{2} || \rho_{AB}^{\text{tr}_{B}}||_{1} =  \text{log}_{2} [1+ 2 \textit{N} (\rho^{AB})  ].
	\label{Ent_N}
\end{equation}
Note that, for the output TMGS, logarithmic negativity can also be evaluated from its covariance matrix $ C_{\text{out}} $ (see Eq.~\eqref{C_out mod}), that contains the sub-covariance matrices $\sigma$ which are responsible for the generation of entanglement. Thus the logarithmic negativity $E$ is
\begin{equation}
	E_N =    \text{max} [ 0, - \text{log}_{2} ( 2 \lambda_{-})],
	\label{CovMat_LogNeg}
\end{equation}
here $ \lambda_{-} $ is the lowest symplectic eigenvalue of $ C_{\text{out}} $, which is obtained through operation of the positive partial transposition~\cite{ GAdesso07,GVidal02} and determines the separability criterion.
The symplectic eigenvalues are expressed as
\begin{equation}
	\lambda_{\pm} = \big[\frac{1}{2} (\tilde{\delta} \pm \sqrt{{\tilde{\delta}^{2}}-4M})\big]^{1/2}, 
	\label{Eign Val Ent}
\end{equation}
where,
$ 	\delta = \det{\alpha} + \det{\beta} - 2 \det{\sigma}$
and
$M= \det{C_{\text{out}}}$. Since the vacuum quadrature variance is $1/2$, 
the evolved TMGS is entangled if $\lambda_{-}<1/2$, that corresponds to $E>0$.

The reference cavity scales are motivated by the many-atom cavity-QED
experiment of Ref.~\cite{JLee14}. For instance, the reported
maximum atom--cavity coupling and cavity and atomic half-widths are $
\frac{g}{2\pi} = 142$ $\text{kHz}$, $\frac{\kappa}{2\pi}=3.99$ $\text{kHz}$, and
$\frac{\gamma}{2\pi}=3.03$ $\text{MHz}$.
These provide frequency scales for an illustrative two-mode RDQBL
extension. The four-level pumping scheme and initially prepared Gaussian
cavity states are additional model assumptions.
Sub-linewidth driving is accessible in related
cavity experiments~\cite{MMucke10}. The gain normalization and input
settings are model assumptions, rather than measured RDQBL parameters.

\begin{figure}[t]
	\centering
	\includegraphics[width=3.0in]{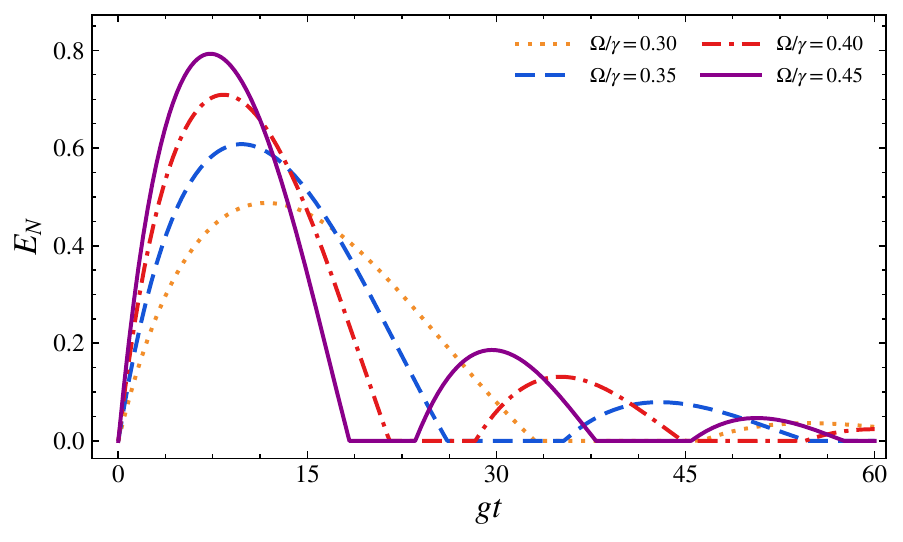}
	\newline
	\caption{Logarithmic negativity $E_N$ is plotted against the normalized interaction time $gt$ for fixed values of $\protect\tau_{1}=\protect%
		\tau_{2}=\protect\tau=0.35$, $\protect\mu_{1}=\protect\mu_{2}=\protect\mu=1$%
		, $g/\gamma\simeq0.046865$, $\protect\varphi_{1}=\protect\varphi_{2}=\protect\phi=0$, $\kappa/\gamma\simeq0.00131683$, $\Delta/\gamma=330$, and $r_{e}/\gamma=7400$. The dotted-orange, dashed-blue, dot-dashed-red
		and solid-purple curves represent the results for $\Omega/\gamma=0.30$, $0.35$, $0.40$, and $0.45$, respectively.
	}
	\label{E_Omega Vs gt}
\end{figure}

To analyze the behavior of entanglement, we plot the logarithmic negativity $E_N$ as function of the normalized interaction time $ gt $ for a range of values of $\Omega_{R1}=\Omega_{R2}= \Omega_{R} $ of the Raman-driving fields by fixing all other parameteric values of the system, as shown in Fig.~\ref{E_Omega Vs gt}. From the figure, entanglement develops from the initially separable input and exhibits extinction and damped revivals. Increasing the driving amplitude over this range raises the first entanglement maximum and moves the first extinction to an earlier interaction time. The curves cross during the subsequent evolution, so increasing \(\Omega\) does not increase entanglement at every fixed time. We note that upon increasing the $\Omega $ of the external field, the coherence between intermediate levels $\ket{ h_{1}} $ and $\ket{ h_{2}}$ via upper atomic level $\ket{e} $ rises. Hence, strength and extinction and damped revivals of entanglement generation, in a given interval of time, in the two output cavity modes increases.

\begin{figure}[t]
	\centering
	\includegraphics[width=3.0in]{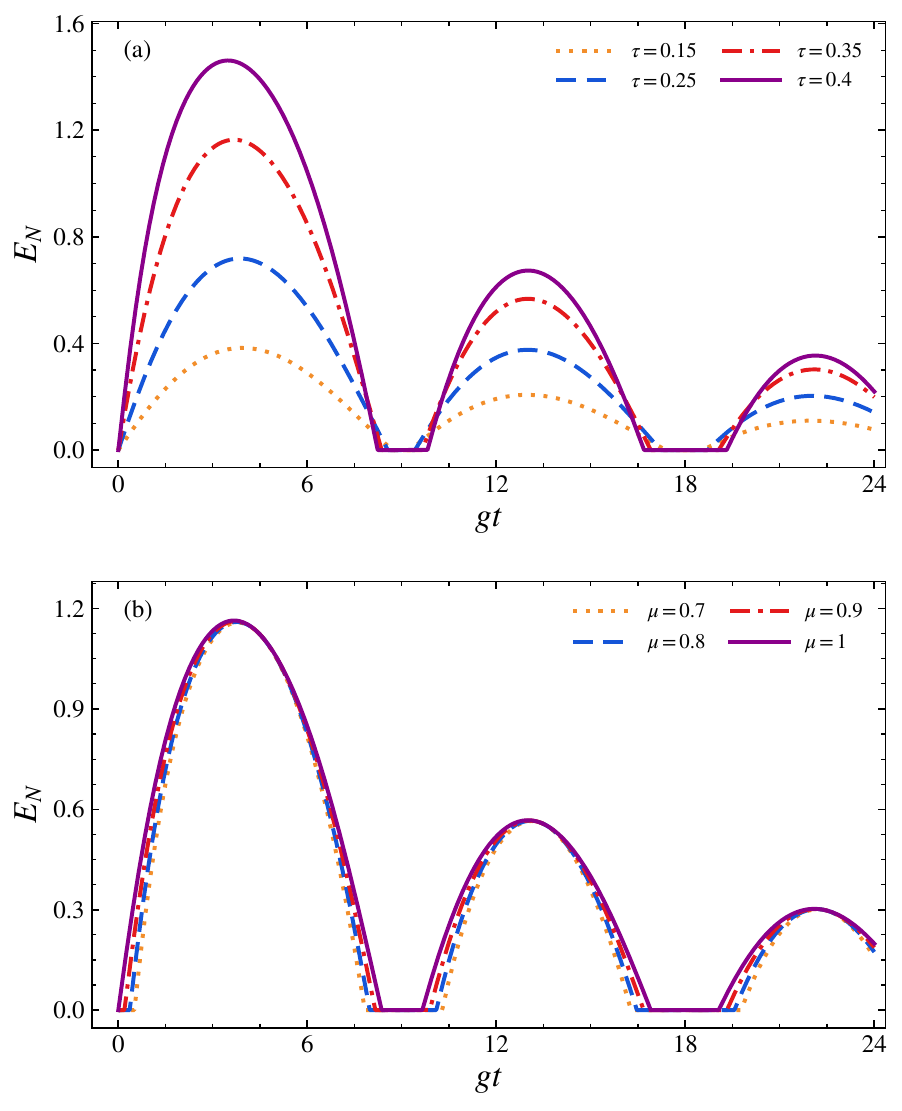}
	\caption{Logarithmic negativity $E_N$ is plotted against the normalized interaction time $gt$. (a) The dotted-orange, dashed-blue, dot-dashed-red and solid-purple curves represent the results for  $\tau=0.15$, $0.25$, $0.35$ and $0.40$, respectively, with $\mu_1=\mu_2=\mu=1$ (b) The dotted-orange, dashed-blue, dot-dashed-red and solid-purple curves represent the results for  $\mu=0.7$, $0.8$, $0.9$ and $1$, respectively, with $\tau_1=\tau_2=\tau=0.35$. Other parameter values are kept fixed, for instance,  $g/\gamma\simeq0.046865$, $\Omega=\gamma$, $\protect\varphi_{1}=\protect\varphi_{2}=\protect\phi=0$, $\kappa/\gamma\simeq0.00131683$, $\Delta/\gamma=330$, and $r_{e}/\gamma=7400$.}
	\label{E_tau_mu Vs gt}
\end{figure}

The influence of non-classicalty $\tau$ and purity $\mu$ on the generation of entanglement at $\Omega=\gamma$ is shown in Fig.~\ref{E_tau_mu Vs gt}. It can be easily seen from Fig.~\ref{E_tau_mu Vs gt}(a), that increasing nonclassicality strengthens the entanglement peaks. Thus, this infers that $ \tau $ of initial Gaussian states triggers an additional coherence in the system, that eventually enhances the generation of entanglement. In Fig.~\ref{E_tau_mu Vs gt}(b), we show that the generation of entanglement is almost independent of the purity $ \mu $ of input general SMGSs of the cavity field. This clearly shows that we can generate entanglement using RDQBL system by employing either pure or mixed input cavity modes, however, this is subject to the nonclassicality of the input modes. 

\begin{figure}[t]
	\centering
	\includegraphics[width=3.0in]{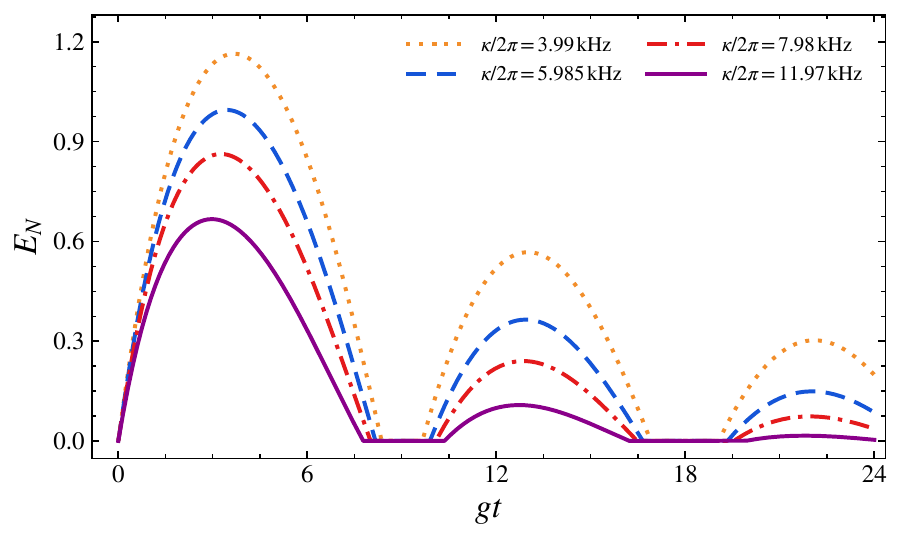}
	\newline
	\caption{Logarithmic negativity $E_N$ is plotted against the normalized interaction time $gt$ for fixed values of $\protect\tau_{1}=\protect%
		\tau_{2}=\protect\tau=0.35$, $\protect\mu_{1}=\protect\mu_{2}=\protect\mu=1$, $\Omega = \gamma$, $g/\gamma\simeq0.046865$, $\protect\varphi_{1}=\protect\varphi_{2}=\protect\phi=0$, $\Delta/\gamma=330$, and $r_{e}/\gamma=7400$. The dotted-orange, dashed-blue, dot-dashed-red and solid-purple curves represent the results for $\kappa/\gamma\simeq0.001316$, $0.001975$, $0.002633$, and $0.003950$, respectively.
		}
	\label{E_Kappa Vs gt}
\end{figure}

Next, as shown in Fig.~\ref{E_Kappa Vs gt}, a clear effect of the cavity damping rate $ \kappa $ on the profile of entanglement $E_N$ is observed. We see that increasing cavity damping reduces the entanglement
peaks and suppresses subsequent revivals. Hence, the cavity damping rates reduces entanglement generation in the proposed system of RDQBL. Remarkably, the system sustains a finite degree of entanglement among the two output cavity modes even for actual loss rates. This behavior is due to the coherence induced by virtue of the coupling between the classical fields and the gain medium which effectively stabilizes photon leakage (cavity losses) and ensures the persistence of quantum correlations within the cavity field. 

\begin{figure}[t]
	\centering
	\includegraphics[width=3.0in]{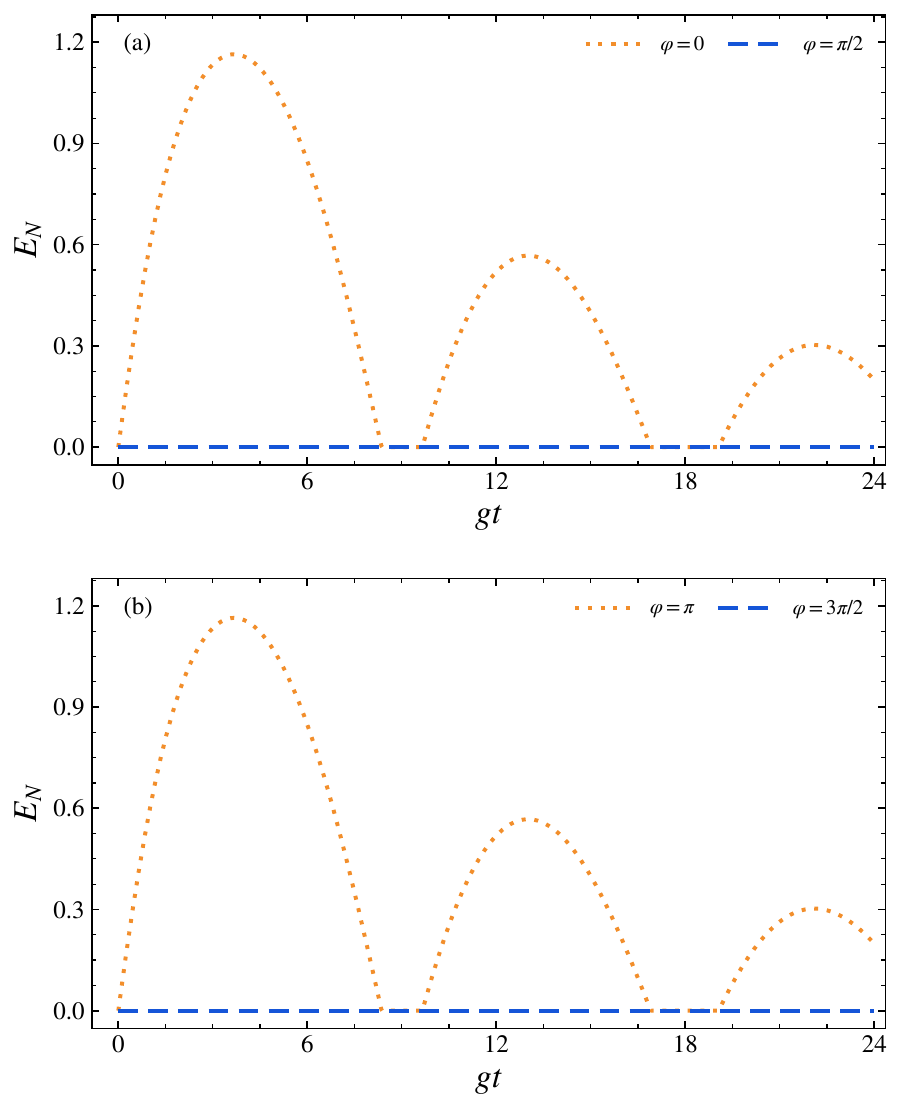}
	\newline
	\caption{Relative-driving-phase dependence of logarithmic negativity $E_N$ is plotted against the normalized interaction time $gt$ for fixed values of $\Omega=\gamma$, $g/\gamma\simeq0.046865$, $\kappa/\gamma\simeq0.00131683$, $\Delta/\gamma= 330$, $r_e/\gamma=7400$, $\varphi_1 = \varphi_2 = 0$, $\tau_1= \tau_2=0.35$, and $\mu_1=\mu_2=1$. The dotted-orange and dashed-blue lines represent the results for (a) $\protect\phi=0$ and $\pi/2$ (b) $\protect\phi=\pi $ and $3\pi/2$, respectively.
		}
	\label{Com Pi}
\end{figure}

Furthermore, in Fig.~\ref{Com Pi}, the  temporal evolution of entanglement is illustrated for the relative phase $\phi=\phi_{2}-\phi_{1}$ between the classical driving fields, with the fixed phases of the cavity modes at $\varphi_{1}=\varphi_{2}=0$. For the parameter values considered, the evolved TMGS via the RDQBL is entangled, and exhibits damped revivals, at $\phi=0$ and disentangled at $\phi=\frac{\pi}{2}$, as can be seen in Fig.~\ref{Com Pi}(a). Similarly, we get exactly the same results when the relative phase is tuned to $\phi =\pi$ and $\phi=3\frac{\pi}{2}$, respectively, as shown in Fig.~\ref{Com Pi}(b). These results indicate that the output TMGS is entangled for $\phi=n\pi$ and separable for $\phi=(2n+1)\pi/2$, where $n=0,1,2,\ldots$. Hence the relative phase $\phi$ of the coupling fields acts as a coherent control parameter that effectively switches entangled states to separable states, and vice versa.
\subsection{Quantum Discord} 
\label{Qntm_Dis_3}
Quantum discord~\cite{PGiorda10,GAdesso10} captures non-classical correlations, beyond entanglement~\cite{NChabar26_ENvsGIP}, present in a composite quantum system~\cite{JOppenheim02,MMWilde13}. Here, our main focus is to explore the Gaussian quantum discord~\cite{XSu14} via the domain of generalized Gaussian measurement protocols for a bipartite CV RDQBL system governed by two-mode covariance matrix $\bar{C}_{\text{out}}=2C_{\text{out}}$. From $\bar{C}_{\text{out}}$, we can easily compute various symplectic invariants, for instance, $ M_1=4\det \alpha$, $ M_2=4\det \beta$, $M_3=4\det \sigma$, and $M_4=\det \bar{C}_{\text{out}}$, and symplectic eigenvalues
\begin{equation}
	\bar{\lambda}_{\pm} = \big[\frac{1}{2} (\bar{\delta} \pm \sqrt{{\bar{\delta}^{2}}-4M_{4}})\big]^{1/2}, \label{Eign Val D}
\end{equation}
with $ 	\bar{\delta} = M_1 + M_2 + 2 M_3$, which together encode how the modes share information~\cite{ASerafini04}. Using these invariants along with the $ \bar{\lambda}_{\pm} $, general expression for Gaussian quantum discord is written as~\cite{GAdesso10,PGiorda10},
\begin{equation}	
	D_G^{1\leftarrow2}=\textit{x}\big(\sqrt{M_{2}}\big)-\textit{x}\big(\bar{\lambda}_{-}\big)-\textit{x}\big(\bar{\lambda}_{+}\big)+\textit{x}\big(\sqrt{\varTheta}\big),
	\label{Disc}
\end{equation}
where
\begin{equation}
	x(y)=\bigg(\frac{y+1}{2}\bigg)\log_2\bigg(\frac{y+1}{2}\bigg)-\bigg(\frac{y-1}{2}\bigg)\log_2\bigg(\frac{y-1}{2}\bigg).
	\label{x(y)}
\end{equation}
and
\begin{equation}
	\varTheta=
	\begin{cases}
		\displaystyle
		\frac{2M_{3}^{2}+(M_{2}-1)(M_{4}-M_{1})+2|	M_{3}|\sqrt{N_{L}}}{(M_{2}-1)^{2}}
		&\text{if } \varPi\leq0,
		\\[1.5em]
		\displaystyle
		\frac{M_{1}M_{2}-M_{3}^{2}+M_{4}-\sqrt{N_{H}}}{2M_{2}}
		&\text{if } \varPi>0.
	\end{cases}
	\label{eq:vartheta}
\end{equation}
with $	\varPi=(M_{4}-M_{1}M_{2})^{2}-(M_{2}+1)M_{3}^2(M_{1}+M_{4})$, $N_{L}=M_{3}^{2}+(M_{2}-1)(M_{4}-M_{1})$, and $N_{H}=M_{3}^{4}+(M_{4}-M_{1}M_{2})^{2}-2M_{3}^{2} (M_{4}+M_{1}M_{2})$. Here, $D_G^{1\leftarrow2}$ denotes discord evaluated by performing local Gaussian measurements on the second cavity mode. The case $\varPi>0$ corresponds to optimal homodyne detection, while $\varPi\le0$ generally corresponds to an optimal finite squeezed Gaussian measurement, including heterodyne detection in particular cases~\cite{GAdesso10}.

\begin{figure}[t]
	\centering
	\includegraphics[width=3.0in]{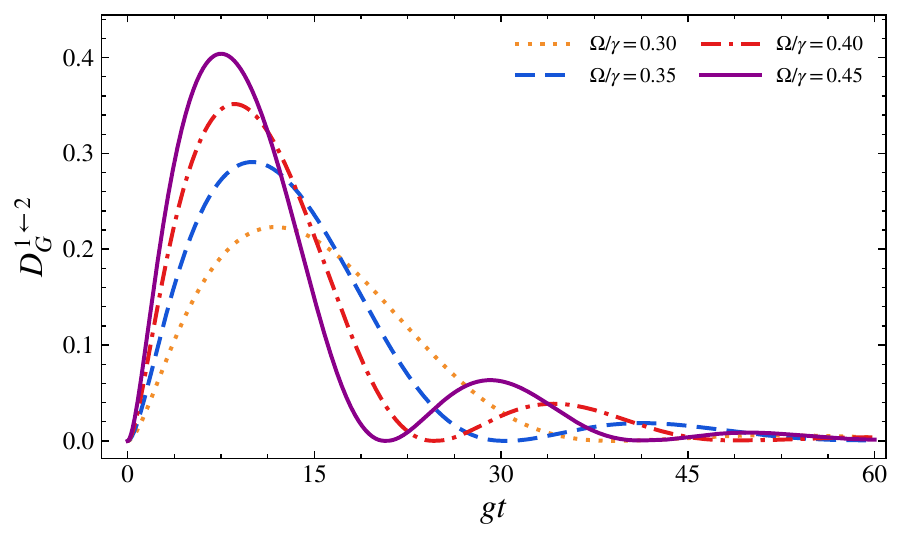}
	\newline
	\caption{The Gaussian discord \(D_G^{1\leftarrow2}\) is plotted against the normalized interaction time $gt$ for fixed values of $g/\gamma\simeq0.046865$, $\varphi_1 = \varphi_2 = \phi=0$, $\kappa/\gamma\simeq0.00131683$, 		\(\Delta/\gamma  = 330\), \(r_e/\gamma =7400\), \(\tau_1=\tau_2=0.35\), and \(\mu_1=\mu_2=1\). The dotted-orange, dashed-blue, dotdashed-red
		and solid-purple curves represent the results for $\Omega/\gamma=0.30$, $0.35$, $0.40$, and $0.45$, respectively.
		}
	\label{D_Omega Vs gt}
\end{figure}

We now graphically examine the generation of bipartite Gaussian quantum discord between the two cavity modes as the RDQBL dynamics evolve the initial SMGSs into a TMGS. Fig.~\ref{D_Omega Vs gt} shows the temporal evolution of Gaussian discord as a function of the normalized time $gt$ for the same driving strengths and input states as Fig.~\ref{E_Omega Vs gt}. From the figure, discord grows from zero, reaches a first maximum, and subsequently displays damped oscillations. Its first maximum increases with \(\Omega\) over the range considered. Although the two measures share an oscillatory character, their extinction behavior is different: discord remains positive during finite intervals in which logarithmic negativity is zero. The observed profile is due to stronger driving of the transitions connecting the intermediate states $\ket{h_1}$ and $\ket{h_2}$ to the common upper state $\ket{e}$ of the four-level atomic system. Hence, this process facilitates the development of atomic coherence and its transfer to the cavity modes, and eventually to Gaussian quantum discord.

\subsection{Comparison of Entanglement and Discord}
\label{Results QC}
\begin{figure}[t]
	\centering
	\includegraphics[width=3.0in]{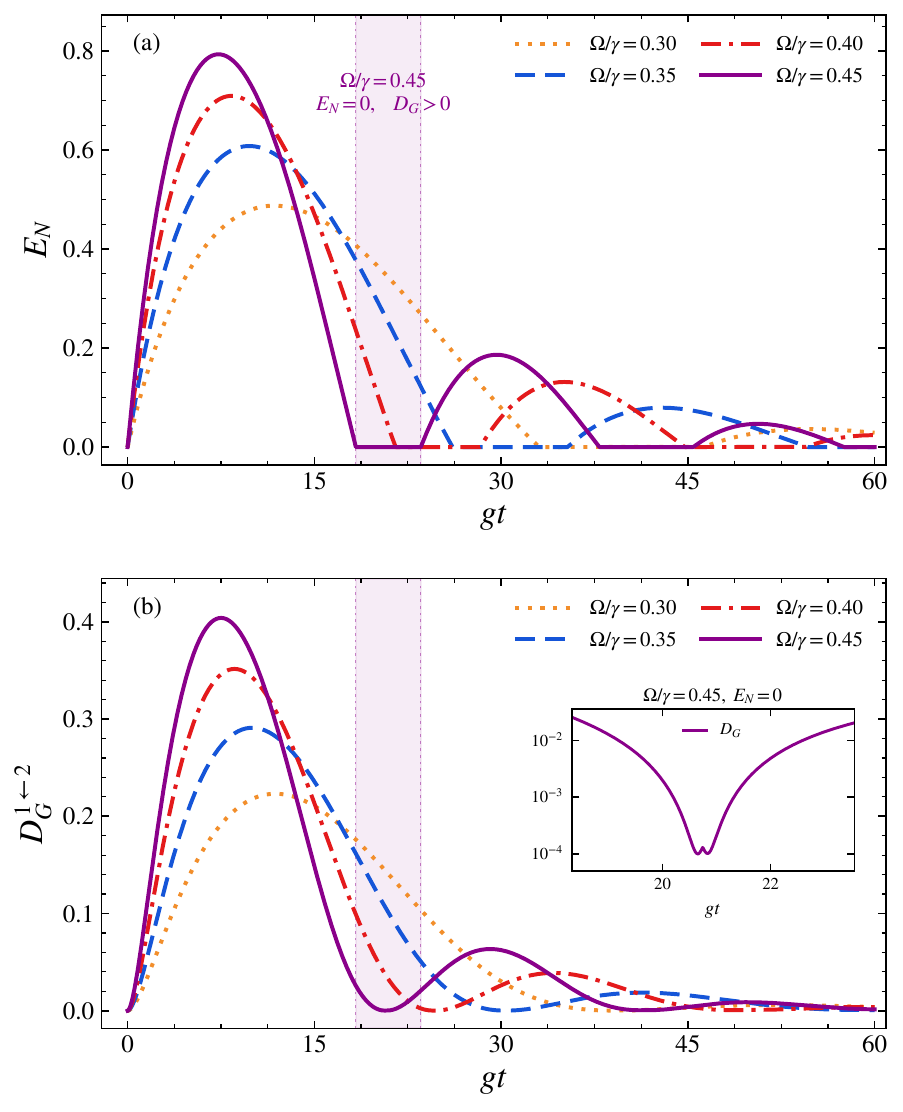}
	\newline
	\caption{(a) Logarithmic negativity \(E_N\) and (b) Gaussian discord \(D_G^{1\leftarrow2}\) are plotted against the normalized interaction time $ gt$ for fixed values of $g/\gamma\simeq0.046865$, $\varphi_1 = \varphi_2 = \phi=0$,
		$\kappa/\gamma\simeq0.00131683$,
		\(\Delta/\gamma = 330\), \(r_e/\gamma= 7400\),
		\(\tau_1=\tau_2=0.35\), and \(\mu_1=\mu_2=1\). The dotted-orange, dashed-blue, dotdashed-red
		and solid-purple curves represent the results for $\Omega/\gamma = 0.30$, $0.35$, $0.40$, and $0.45$, respectively. The shaded strip,
		\(18.326\lesssim gt\lesssim23.550\), applies to the purple curve and shows a separable state with positive Gaussian discord. The inset of
		Fig.~(b) magnifies its discord over this interval using a logarithmic
		vertical scale; both main panels use linear scales. At \(gt=19\), the
		purple curve gives \(E_N=0\) and
		\(D_G^{1\leftarrow2}\simeq0.01283\)
		}
	\label{Comb O}
\end{figure}

To further get insight, in this section, we compare quantum entanglement and discord~\cite{SUllah19_QCinCEL, HSQureshi18} for the same evolving states. Hence, entanglement and Gaussian discord are plotted against normalized interaction time $gt$ for distinct values of $ \Omega $, as shown in Fig.~\ref{Comb O}(a) and (b), respectively. For the purple curve, \(\Omega/\gamma=0.45\), the
shaded interval $18.3266\lesssim gt\lesssim23.5502$
is separable while Gaussian discord remains positive. For example, at
\(gt=19\) we find $ E_N=0$, $D_G^{1\leftarrow2}\simeq0.01283$, and $
\lambda_-\simeq0.52363>\frac12$,
where \(\lambda_-\) is the minimum symplectic eigenvalue of the partially
transposed covariance matrix. With the vacuum variance convention
\(1/2\), the two-mode Gaussian PPT criterion establishes separability when
\(\lambda_-\ge1/2\). The inset of Fig.~\ref{Comb O}(b) uses a logarithmic vertical
scale to resolve the positive discord throughout the highlighted
interval, whose numerically determined minimum is approximately
\(9.90\times10^{-5}\). The shaded strip concerns this particular
driving strength; the separable intervals shift between the four curves.
Indeed, there is no common finite interval within \(0<gt\le60\) in which
all four plotted states are simultaneously separable. These results
identify separable Gaussian states with nonzero Gaussian discord, without
implying a universal ordering of the numerical values of the two measures. We expect that this aspect of quantum correlations in a single setup could facilitate more useful promising applications in secured information and communications processes.

\section{Conclusion}\label{sec:conclusion}
In this paper, we have investigated the dynamics and coherent control of quantum entanglement and discord between two cavity modes in a RDQBL system. We consider initially uncorrelated SMGSs and use the covariance matrix formalism to examine how classical driving, input-state properties, and cavity loss rates control the two-mode correlations in the resulting TMGS of the cavity field. The findings show the roles for the driving fields amplitude and relative phase, for example, the Rabi frequency controls the oscillatory generation and revival of entanglement and discord, while the relative phase facilitates controlled switching of quantum correlations. 

Within the parameter ranges studied, increasing the Rabi frequency enhances the first correlation peaks and advances the first
entanglement extinction. The relative phases \(\varphi=n\pi\) and \(\varphi=(2n+1)\pi/2\) of Raman-fields, with the input-mode phases fixed, generate entangled and separable states, respectively. This demonstrates phase-controlled switching of entanglement. Furthermore, increasing input nonclassicality strengthens entanglement, whereas varying the input purity at fixed nonclassicality has a comparatively small but nonzero effect. Cavity damping suppresses revivals of entanglement, although finite entanglement survives at the nonzero loss rates considered.

Finally, the comparison between entanglement and Gaussian discord reveals temporal regimes in which discord persists after entanglement has vanished. These separable yet discordant states show that the disappearance of entanglement does not imply the complete loss of quantum correlations and therefore identify quantum correlations beyond entanglement within the Gaussian description. The RDQBL therefore provides a theoretical setting for controlling both entanglement and correlations beyond it through experimentally adjustable parameters. It is worth noting that the chosen frequency
scales are motivated by cavity-QED experiments. Hence, our findings identify conditions for extending their persistence and motivate further investigation of their operational value in CV quantum information protocols.

\bibliography{bibliography_QCs}	
		
\end{document}